# The Generalized Radius Function: Shell Geometry and Statistical Applications

**Elsayed A. H. Elamir**
Department of Management and Marketing, College of Business Administration, Kingdom of Bahrain
Email: shabib@uob.edu.bh

**Abstract**

The generalized radius function is defined as a quantile of absolute deviations from an arbitrary centre and is used to examine the structure of continuous univariate distributions across different probability levels. Its fundamental and differential properties are established, providing a direct link between probability concentration, directional imbalance at the interval boundaries and probability expansion. We study the statistical properties of empirical radius profiles and their minimizing centres with particular attention to consistency, asymptotic normality, distribution-free inference and robustness. Under suitable regularity conditions, local radius minima are shown to converge to isolated density modes as the probability level approaches zero. A Monte Carlo study evaluates estimation accuracy, confidence interval coverage and the recovery of concentration regions. The results indicate improved performance with increasing sample size although expansion estimates become unstable in regions of low boundary density and the identification of persistent concentration regions remains sensitive to cross scale matching criteria. An application to real data demonstrates how the associated shell fields complement the radius profile in describing distributional asymmetry, probability concentration and geometric structure.

ORCID: 0000-0002-9430-072X

# 1 Introduction

Distributional summaries based on a predetermined centre and scale can obscure asymmetric concentration, heterogeneous density and multiple concentration regions. Quantile-based methods offer an alternative to moment-based descriptions, particularly for heavy-tailed or heterogeneous data (Elamir & Seheult, 2003; Hampel, 1986; Van Der Vaart & Wellner, 1996). Minimum volume set theory and highest density regions provide broader concentration constructions, the latter permitting disconnected regions (Polonik, 1997). Distance to measure methods integrate distance quantiles over probability levels (Chazal et al., 2011; Proksch et al., 2022). The inverse radius also has a nearest neighbour density estimation interpretation (Olsen et al., 2024) while conventional kernel estimators average over distance-based neighbourhoods (Ameijeiras-Alonso et al., 2021; Silverman, 1981). Recent boundary adaptive and shape constrained density estimators emphasize issues arising from support geometry (Racine et al., 2024). Multiscale modality diagnostics, including kernel smoothing and SiZer, investigate the stability of features under changing bandwidth (Chaudhuri & Marron, 1999; Silverman, 1981). Density valley partitioning offers another perspective (Chasani & Likas, 2025).

Quantile-based methods provide a flexible framework for distributional characterization and statistical inference across probability levels (Aghamohammadi, 2026). Differential approaches have also been employed in density reconstruction from empirical distributional representations (Provost et al., 2022) while influence functions and breakdown points remain fundamental tools for assessing statistical robustness (Ronchetti, 2021).

The present study extends the quantile-based geometric formulation of the radius function

$$G(v) = \text{Med}|X - v|, \quad v \in \mathbb{R},$$

to develop a generalized radius function for investigating the structural characteristics of probability distributions across different probability levels introduced by (Elamir, 2026). We investigate the radius required to enclose a prescribed probability while allowing both the centre and probability level to vary. Minimizing this radius yields a shortest connected probability interval which is related at half probability to the shorth (Grubel, 1988). Classical and non-smooth differential analysis is employed to establish its mathematical properties and derive the associated shell skewness and expansion fields. The resulting framework integrates distributional characterization, nonparametric estimation, statistical inference and multiscale concentration analysis with particular emphasis on directional imbalance, robustness and the identification of concentration regions.

The principal contribution of this study is threefold. First, it develops a differential characterization of the generalized radius function, enabling boundary density reconstruction and the analysis of non-smooth distributional structures. Second, it establishes the statistical properties of empirical radius profiles with particular attention to asymptotic inference, robustness and the consistency of minimizing centres. Third, it introduces a multiscale approach for identifying and assessing concentration regions through variations in probability levels. While distance quantiles and shortest probability intervals have been used in statistical theory, the contribution of the proposed framework lies in bringing these concepts together within a coherent differential, inferential and geometric representation of probability distributions.

Section 2 introduces generalize radius function and establishes the fundamental and differential properties. Section 3 develops estimation, confidence inference and robustness. Section 4 studies shell fields and multiscale concentration. Section 5 presents a Monte Carlo study. Section 6 applies the framework to eruption durations data and Section 7 concludes.

# 2 Generalized radius function

Let $X$ be a continuous random variable with cumulative distribution function $F$ and probability density function $f$. For a given centre $v \in \mathbb{R}$, define the distribution function of the absolute deviation $|X - v|$ as

$$F_v(r) = P(|X - v| \leq r), \qquad r \geq 0.$$

For a probability level $p \in (0,1)$, the generalized radius function is defined as

$$G_p(v) = \inf\{r \geq 0 : F_v(r) \geq p\}.$$

Equivalently,

$$G_p(v) = Q_p(|X - v|), \qquad v \in \mathbb{R},$$

where $Q_p$ denotes the quantile of order $p$. Thus, $G_p(v)$ represents the smallest radius of an interval centred at $v$ containing at least a proportion $p$ of the underlying probability mass. The median radius corresponds to the case

$$G_{0.5}(v) = \text{Med}|X - v|, \qquad v \in \mathbb{R},$$

By continuity of $F$,

$$F\left(v + G_p(v)\right) - F\left(v - G_p(v)\right) = p.$$

Consequently, the probability interval

$$I_p(v) = \left[v - G_p(v), v + G_p(v)\right],$$

contains exactly probability mass $p$.

Unlike conventional dispersion measures defined relative to a fixed location, the generalized radius function varies jointly with the centre $v$ and the probability level $p$. This two-dimensional dependence provides a unified multiscale framework for characterizing local probability concentration, directional asymmetry and the underlying distributional structure.

## 2.1 Fundamental properties

Several fundamental properties of the generalized radius function are established to characterize its mathematical stability, equivariance under location and scale transformations, and geometric interpretation.

**Proposition 1.** (Fundamental properties)

(i) The radius is strictly positive for $p$ in $(0,1)$. For $0 < p_1 < p_2 < 1$, the radius and the probability intervals are nested

$$G_{p_1}(v) \leq G_{p_2}(v), \qquad I_{p_1}(v) \subseteq I_{p_2}(v).$$

(ii) For fixed $p$, the radius is 1-Lipschitz in its centre

$$\left|G_p(v_1) - G_p(v_2)\right| \leq |v_1 - v_2|.$$

(iii) For $Y = a + bX$ where $a$ is real and $b \neq 0$, location-scale equivariance holds

$$G_{p,Y}(v) = |b|G_{p,X}((v - a)/b).$$

(iv) The radius is coercive:

$$G_p(v) \to \infty \quad as \ |v| \to \infty.$$

A nonempty compact set of minimizing centres and its minimum value are therefore defined by

$$v_p^* = M_p = \underset{v \in \mathbb{R}}{\text{argmin}} G_p(v), \qquad G_p^* = \min_{v \in \mathbb{R}} G_p(v).$$

Every minimizing centre is the midpoint of a shortest connected probability interval. At $p = 0.5$ its length is the shorth length (Grubel, 1988).

(v) Normalize by the positive minimum radius to obtain

$$H_p(v) = \frac{G_p(v)}{G_p^*}, \qquad C_p(v) = \frac{1}{H_p(v)} = \frac{G_p^*}{G_p(v)}.$$

These satisfy $H(v) \geq 1$ and $0 \leq C_p(v) \leq 1$, with

$$H_p(v) = 1 \Leftrightarrow C_p(v) = 1 \Leftrightarrow v \in v_p^*.$$

(vi) If the distribution is symmetric about $\mu$, then $G_p(\mu + t) = G_p(\mu - t)$. If its density is also unimodal, $\mu$ minimizes the radius at every probability level.

*Proof.* Positivity and nesting follow from continuity and quantile monotonicity. The reverse triangle inequality bounds the absolute difference of the two distance random variables by $|v_1 - v_2|$, giving (ii). The identity $|Y - v| = |b||X - (v - a)/b|$ gives (iii). For fixed $r$, $P(|X - v| \leq r) \leq P(|X| \geq |v| - r)$ tends to zero as $|v|$ increases, proving coercivity. Continuity and coercivity give the compact minimizing set and a strictly positive minimum. Part (v) follows by division. Symmetry gives equal distance laws at reflected centres. For a symmetric unimodal density, an interval of prescribed length centred at $\mu$ maximizes enclosed probability; taking the corresponding quantile proves (vi).

**Proposition 2.** (Nonconvexity and multimodality)

The radius need not be convex or quasiconvex. Consider, for example, the Gaussian mixture

$$X \sim 1/3\, N(-2, 0.5^2) + 1/3\, N(0, 0.5^2) + 1/3\, N(4, 0.5^2).$$

*Proof.* At every continuity point with positive density, the identity in Section 4.2 gives $G_p(v)/p \to 1/[2f(v)]$ as $p$ decreases to zero. The mixture has smaller density at $-1$ than at both $-2$ and 0; thus $G_p(-1)$ exceeds both endpoint radii for sufficiently small $p$. This violates quasiconvexity and hence convexity.

**Proposition 3.** (Distributional characterization)

The generalized radius surface $\{G_p(v): v \in \mathbb{R},\ p \in (0,1)\}$ uniquely determines the underlying probability distribution. In particular,

$$F_v(r) = \sup_{0<p<1} \{p: G_p(v) \leq r\}, \qquad r \geq 0.$$

where the supremum of an empty set is taken as zero.

*Proof.* By inversion of the defining lower quantile,

$$G_p(v) \leq r \quad \Leftrightarrow \quad p \leq F_v(r).$$

For any $a < x$, setting $v = (a + x)/2$ and $r = (x - a)/2$, gives by continuity of $F$,

$$F_v(r) = F(x) - F(a).$$

Letting $a \to -\infty$ yields

$$F(x) = \lim_{a \to -\infty} F_{\frac{a+x}{2}} \left(\frac{x - a}{2}\right).$$

Hence, the generalized radius surface uniquely determines $F$.

Note that as $p \to 1$, $\lim_{p \to 1} G_p(v) \to \text{ess sup}|X - v|$, which may be infinite for distributions with unbounded support.

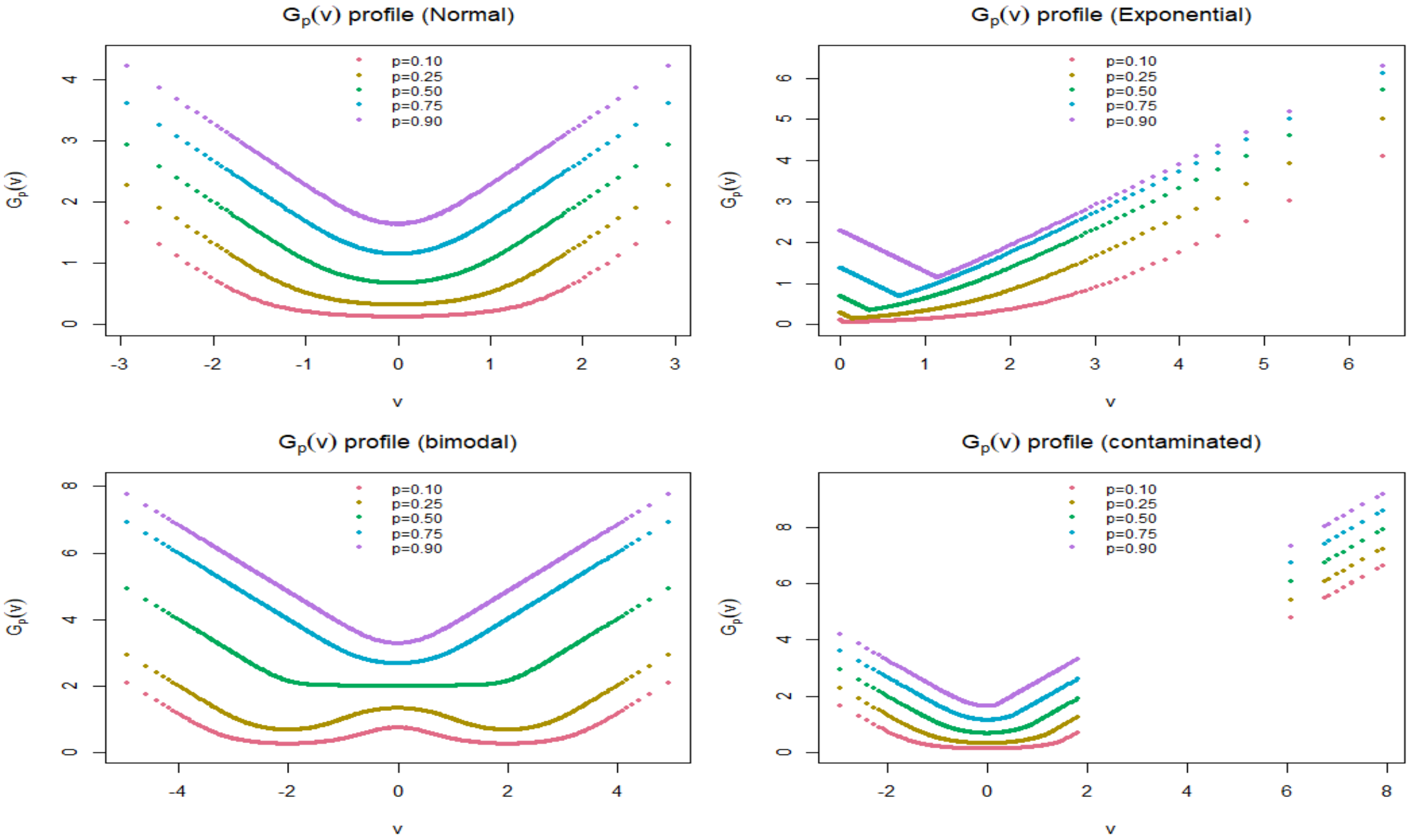

Figure 1. Radius profiles from 500 equally spaced quantiles of $N(0,1)$, exponential (1), bimodal (normal with $\mu = (-2,2)$, $\sigma = 0.5$ and weight 0.5) and contaminated (standard normal and 10% normal with $\mu = 7$ and $\sigma = 1$) distributions at five probability levels.

Figure 1 illustrates nested profiles, the shift of the exponential concentration centre and the merging of distinct low radius regions as probability increases. The contaminated example shows a concentrated main region separated from centres requiring much larger radii.

## 2.2 Differential properties

Define the lower and upper boundaries of the probability interval as

$$L_p(v) = v - G_p(v), \qquad R_p(v) = v + G_p(v).$$

The defining probability identity is $F\left(R_p(v)\right) - F\left(L_p(v)\right) = p$. Assume that $f$ is continuous in neighbourhoods of both boundaries and that their combined density is positive. The implicit function theorem then gives local continuous differentiability in the two arguments.

**Proposition 4. (Boundary density differential identities)**

Under the preceding conditions, the center and probability derivatives are

$$\Gamma_p(v) := \frac{\partial G_p(v)}{\partial v} = \frac{f\left(L_p(v)\right) - f\left(R_p(v)\right)}{f\left(L_p(v)\right) + f\left(R_p(v)\right)}.$$

$$\Lambda_p(v) = \frac{\partial G_p(v)}{\partial p} = \frac{1}{f\left(L_p(v)\right) + f\left(R_p(v)\right)}.$$

*Proof.* Differentiating $F\left(R_p(v)\right) - F\left(L_p(v)\right) = p$ with respect to $p$ and then $v$ gives, respectively,

$$\left[f\left(R_p(v)\right) + f\left(L_p(v)\right)\right]\frac{\partial G_p(v)}{\partial p} = 1,$$

and

$$f(R)(1 + \Gamma) - f(L)(1 - \Gamma) = 0.$$

Solving yields the two displayed derivatives.

The shell skewness field $\Gamma$ is a normalized directional contrast in $[-1,1]$, whereas the positive expansion field $\Lambda$ is large when the combined boundary density is low. Define the boundary concentration

$$S_p(v) = \frac{1}{\Lambda_p(v)} = f\left(L_p(v)\right) + f\left(R_p(v)\right).$$

Solving the two derivative identities for the individual densities yields

$$f\left(L_p(v)\right) = \frac{1 + \Gamma_p(v)}{2\Lambda_p(v)}, \qquad f\left(R_p(v)\right) = \frac{1 - \Gamma_p(v)}{2\Lambda_p(v)}.$$

These identities integrate directional imbalance and absolute boundary concentration. If $f$ is continuously differentiable at the boundaries, differentiating the centre derivative again yields

$$G_p''(v) = \frac{4[f'(L)f(R)^2 - f'(R)f(L)^2]}{[f(L) + f(R)]^3}.$$

Indeed, $L' = 1 - \Gamma = 2f(R)/[f(L) + f(R)]$ and $R' = 1 + \Gamma = 2f(L)/[f(L) + f(R)]$; substituting these derivatives into the quotient rule proves the expression.

## 2.3 Clarke generalized derivative

The Lipschitz radius may be non-smooth at support boundaries or changes of active empirical distances. Clarke's generalized derivative (Clarke, 1990) is defined using the classical differentiability set $K_p$ as

$$\partial_C G_p(v) = \text{conv}\{\lim_{k \to \infty} G_p{}'(v_k) : v_k \to v,\ v_k \in K_p\},$$

Taking the convex hull of all convergent gradient limits gives the compact interval

$$\partial_C G_p(v) = \left[\underline{\Gamma}_p(v), \overline{\Gamma}_p(v)\right],$$

Its endpoints are the limit inferior and limit superior of nearby classical derivatives. Proposition 1 implies that the interval is contained in $[-1,1]$.

**Proposition 5. (Classical and one-sided Clarke derivatives)** If the radius is continuously differentiable near $v$, then

$$\partial_C G_p(v) = \{\Gamma_p(v)\}.$$

If the radius is continuously differentiable separately on either side of $v$ and the limiting slopes are finite, define

$$\Gamma_p^-(v) = \lim_{u \uparrow v} G_p'(u), \qquad \Gamma_p^+(v) = \lim_{u \downarrow v} G_p'(u).$$

These are also the left and right difference quotient derivatives. Therefore, the generalized derivative equals

$$\partial_C G_p(v) = \left[\min\{G_{p,-}'(v), G_{p,+}'(v)\}, \max\{G_{p,-}'(v), G_{p,+}'(v)\}\right].$$

*Proof.* The mean value theorem identifies the one-sided difference quotient limits with the limiting classical slopes. Their convex hull is the displayed interval (a singleton in the continuously differentiable case). Negative to positive slopes imply a strict minimum and the reverse implies a strict maximum. Zero in the interval is necessary for a local extremum but does not distinguish its type.

The interval width lies in [0,2] and describes non-smooth geometry. Its midpoint is a directional summary and it is not necessarily a classical derivative.

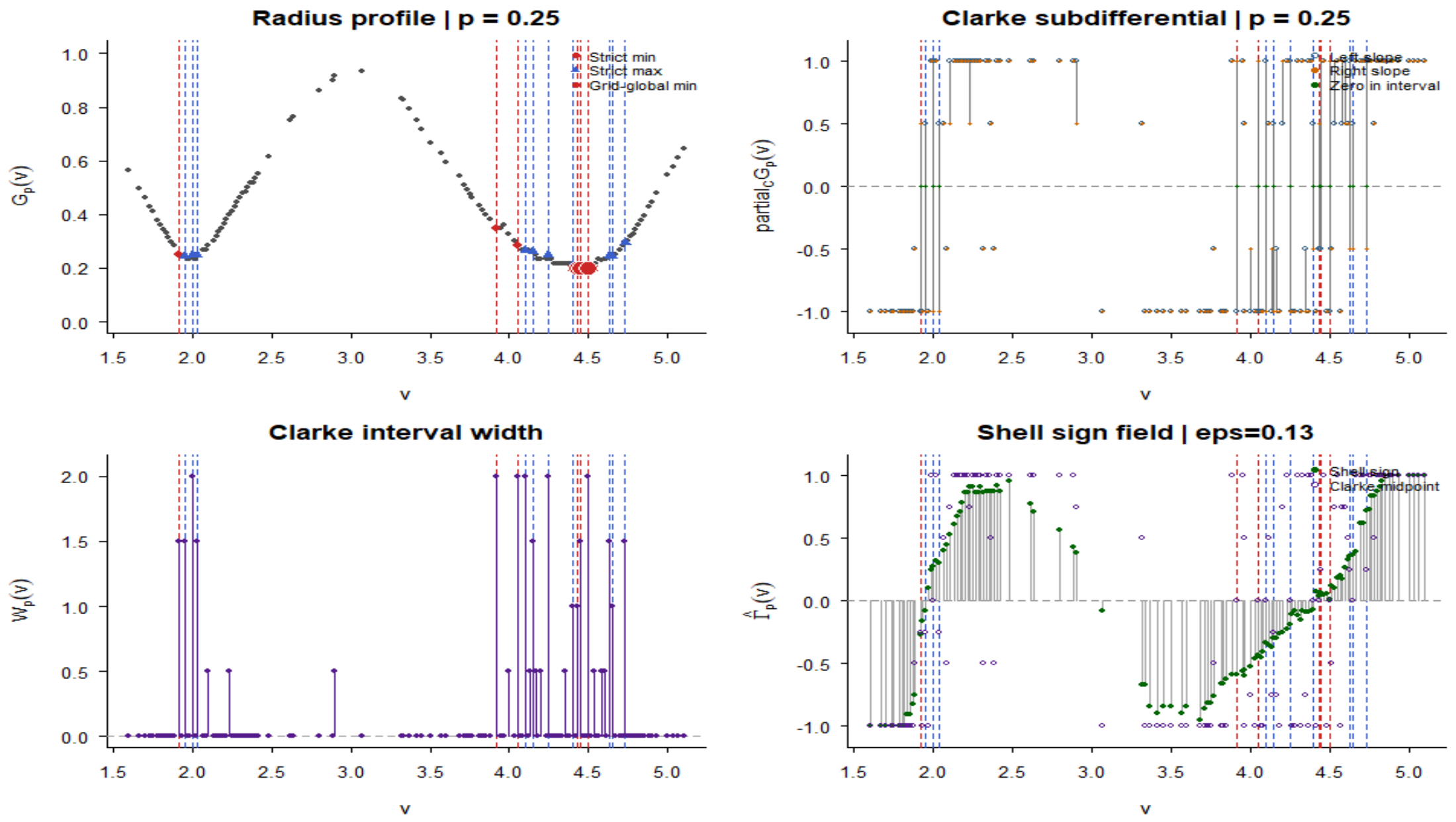

Figure 2. Empirical radius and Clarke diagnostics for old faithful eruption durations data ($n = 272$) at $p = 0.25$.

Figure 2 shows empirical radius and Clarke diagnostics for old faithful eruption durations data given in R-Software (R Core, 2026). It shows concentration near 2.0 and 4.5 minutes separated by a broad maximum near 3.0 minutes. The Clarke interval usually collapses to one slope, widening at active distance changes; its width highlights non-smooth transitions. Closely spaced candidate turns reflect empirical irregularities.

# 3. Statistical estimation and inference

Let $X_1, \ldots, X_n$ be independent and identically distributed observations from $F$. Unless otherwise stated, the inverse empirical CDF quantile convention is used.

## 3.1 Estimation and consistency

The empirical generalized radius function is defined as

$$\hat{G}_{p,n}(v) = \inf\{r \geq 0: \hat{F}_{v,n}(r) \geq p\},$$

where the empirical distribution function of the distances is

$$\hat{F}_{v,n}(r) = \frac{1}{n} \sum_{i=1}^{n} \mathbf{1}_{\{|X_i - v| \leq r\}}$$

Equivalently,

$$\hat{G}_{p,n}(v) = \hat{Q}_p(|X_1 - v|, \ldots, |X_n - v|),$$

where $\hat{Q}_p$ denotes the empirical quantile of order $p$.

The empirical generalized radius function can be computed using the quantile() function in R. The default interpolated quantile estimator (R type 7) is a convex combination of adjacent ordered distances with interpolation weights depending only on $n$ and $p$ (Hyndman & Fan, 1996; R Core, 2026). However, the interpolated estimator does not necessarily attain the prescribed empirical probability mass. In contrast, the inverse empirical quantile estimator (R type 1) satisfies $\frac{1}{n}\sum_{i=1}^{n} \mathbf{1}\{|X_i - v| \leq \hat{G}_{p,n}(v)\} \geq p$. and therefore, conforms exactly to the generalized radius definition as the smallest radius enclosing at least a proportion $p$ of the observations.

### Theorem 1. (Strong consistency)

For fixed $v$ and $p$, suppose that the population quantile is uniquely identified. For every sufficiently small $\delta > 0$,

$$F_v\big(G_p(v) - \delta\big) < p < F_v\big(G_p(v) + \delta\big).$$

Then

$$\hat{G}_{p,n}(v) \xrightarrow{\text{a.s.}} G_p(v) \quad \text{as } n \to \infty.$$

*Proof.* By Glivenko–Cantelli,

$$\sup_{r \geq 0} \left|\hat{F}_{v,n}(r) - F_v(r)\right| \xrightarrow{\text{a.s.}} 0.$$

Consequently, the empirical probabilities evaluated at $G_p(v) - \delta$ and $G_p(v) + \delta$ lie below and above $p$, respectively, thereby bounding the empirical quantile between these two radii. Since $\delta$ is arbitrary, almost sure convergence follows. Adjacent empirical quantiles used for interpolation obey the same bracketing.

### Corollary 1. (Uniform consistency on compact sets)

If the identification condition of Theorem 1 holds for every $v$ in a compact set $K$, then for fixed $p$,

$$\sup_{v \in K} \left|\hat{G}_{p,n}(v) - G_p(v)\right| \xrightarrow{\text{a.s.}} 0.$$

*Proof.* Both empirical and population profiles are 1-Lipschitz. By compactness, for an $\delta > 0$, there exists a finite $\delta$-net $\{v_1, \ldots, v_m\} \subset K$ such that every $v \in K$ satisfies $|v - v_j| \leq \delta$ for some $j$. Consequently,

$$\sup_{v \in K} \left|\hat{G}_{p,n}(v) - G_p(v)\right| \leq \max_{1 \leq j \leq m} \left|\hat{G}_{p,n}(v_j) - G_p(v_j)\right| + 2\delta.$$

By Theorem 1, the maximum converges almost surely to zero. Letting $\delta \downarrow 0$ along a countable sequence establishes uniform almost sure convergence.

### Theorem 2. (Consistency of minimum radius centres)

Fix $p \in (0,1)$ and assume the identification condition of Theorem 1 holds at every real centre. Let $M_p = \arg\min_{v \in \mathbb{R}} G_p(v)$ be the population set of global minimizers and let $\hat{v}_{p,n}$ be any empirical global minimizer obtained using either the inverse empirical quantile or type-7 interpolation. Then, almost surely,

$$dist(\hat{v}_{p,n}, M_p) \to 0, \text{and } \min \hat{G}_{p,n}(v) \to min\ G_p(v).$$

In particular, if $M_p$ is a singleton, then $\hat{v}_{p,n} \to v_p^*$ almost surely.

*Proof.*

Choose $A > 0$ such that $P(|X| > A) < p/2$. By the strong law of large numbers, both empirical quantile estimators eventually satisfy $\hat{G}_{p,n}(v) \geq |v| - A$ for $|v| > A$. Together with pointwise consistency, this bound confines all empirical minimizers to a deterministic compact interval $K$ containing $M_p$. Uniform consistency on $K$ ensures convergence of the minimum radius values. By continuity and compactness, $G_p(v)$ is bounded strictly above its minimum on any nonempty subset of $K$ at distance at least $\delta > 0$ from $M_p$. Uniform convergence therefore implies $\text{dist}(\hat{v}_{p,n}, M_p) \to 0$ almost surely.

## 3.2 Asymptotic normality and confidence inference

The classical fixed centre quantile limit has an expansion field representation (Bahadur, 1966; Van Der Vaart & Wellner, 1996).

**Theorem 3.** (Asymptotic normality)

For fixed $v \in \mathbb{R}$ and $p \in (0,1)$, let $L_p(v) = v - G_p(v), \qquad R_p(v) = v + G_p(v).$ Assume that $f$ is continuous in neighbourhoods of both boundaries and that $S_p(v) = f\left(L_p(v)\right) + f\left(R_p(v)\right) > 0$. Then,

$$\sqrt{n}\left[\hat{G}_{p,n}(v) - G_p(v)\right] \xrightarrow{d} N\left(0, \sigma_p^2(v)\right),$$

where

$$\sigma_p^2(v) = \frac{p(1-p)}{\left[f\left(L_p(v)\right) + f\left(R_p(v)\right)\right]^2}.$$

*Proof.* The distance variable $|X - v|$ has density

$$f_v(r) = f(v+r) + f(v-r).$$

At the radius, this density equals $S_p(v) > 0$. The Bahadur representation gives

$$\hat{G}_{p,n}(v) - G_p(v) = \frac{p - \hat{F}_{v,n}\left(G_p(v)\right)}{S_p(v)} + o_P\left(n^{-1/2}\right).$$

Since $F_v\left(G_p(v)\right) = p$, the central limit theorem gives

$$\sqrt{n}\left[\hat{F}_{v,n}\left(G_p(v)\right) - p\right] \xrightarrow{d} N(0, p(1-p)).$$

Slutsky's theorem,

$$\sqrt{n}\left[\hat{G}_{p,n}(v) - G_p(v)\right] \xrightarrow{d} N\left(0, \sigma_p^2(v)\right),$$

where

$$\sigma_p^2(v) = p(1-p)/S_p^2(v) = p(1-p)\Lambda_p^2(v).$$

The corresponding first-order variance approximation is

$$Var\left(\hat{G}_{p,n}(v))\right) \approx \frac{p(1-p)}{n}\Lambda_p^2(v).$$

Thus, low combined boundary density increases the asymptotic variance and, consequently, statistical uncertainty in radius estimation.

With left and right shell counts defined in Section 4.1, estimate the standard error as

$$\widehat{SE}(v) = \hat{\Lambda}_{p,\varepsilon}(v)\sqrt{\frac{p(1-p)}{n}}, \quad \hat{\Lambda}_{p,\varepsilon}(v) = \frac{2n\varepsilon}{N_L(v) + N_R(v)}.$$

A simple sufficient bandwidth condition is $\varepsilon \to 0$ and $\sqrt{n}\varepsilon \to \infty$. The radius error is $O_p\left(n^{-1/2}\right)$, hence $o_p(\varepsilon)$; the shell windows around the estimated boundaries can be bracketed by fixed-boundary windows of widths $2\varepsilon(1 \pm \eta)$ on events of probability tending to one for any $\eta > 0$.

An approximate pointwise confidence interval of level $1 - \alpha$ for $G_p(v)$ is given by

$$\hat{G}_{p,n}(v) \pm z_{1-\alpha/2}\sqrt{\frac{p(1-p)}{n}}\hat{\Lambda}_p(v).$$

Truncate the lower endpoint at zero. This is a fixed center pointwise interval.

**Theorem 4.** (Distribution-free intervals)

For a fixed centre, write $D_{(j)}(v)$ for the ordered distances, with $D_{(0)} = 0$ and $D_{(n+1)} = \infty$. If $B$ is Binomial$(n, p)$, choose $k, l$ with $0 \leq k \leq l \leq n + 1$ and $P(k \leq B \leq l - 1) \geq 1 - \alpha$. Then

$$P\{D_{(k)}(v) \leq G_p(v) \leq D_{(l)}(v)\} \geq 1 - \alpha.$$

For a simultaneous band use the inverse empirical quantile $Q_{v,n}$ extended to 0 for arguments $\leq 0$ and $\infty$ for arguments $\geq 1$, and define

$$Q_{v,n}(p - \delta_n) \leq G_p(v) \leq Q_{v,n}(p + \delta_n),$$

where $\delta_n = 2\sqrt{\log(2/\alpha)/2n}$. The inequalities hold simultaneously for all real $v$ and $p$ in (0,1) with probability at least $1 - \alpha$ .

*Proof.* For fixed $v, p$ the count below the true radius has the Binomial $(n, p)$ law, by continuity. The order statistic bracketing event is exactly the stated binomial event (up to null boundary ties). The simultaneous Dvoretzky–Kiefer–Wolfowitz (DKW) inequality (Massart, 1990) bounds the empirical CDF error by $\delta_n/2$ with probability at least $1 - \alpha$. Every closed interval probability error is then at most $\delta_n$, by the two endpoint errors, including the left limit at the lower endpoint. This holds jointly for all distance cumulative distribution functions and their inversion yields the band.

**Corollary 2.** (Confidence sets for minimizing centres)

For a fixed probability $p$, denote the simultaneous lower and upper bounds of Theorem 4 by $a_p(v)$ and $b_p(v)$, respectively. Let $G_p^*$ be the global minimum radius and $M_p$ the set of its minimizing centres. Define

$$\inf_v a_p(v) \leq G_p^* \leq \inf_v b_p(v).$$

$$C_{1p} = \{v: a_p(v) \leq \inf_w b_p(w)\}.$$

With probability at least $1 - \alpha$, the displayed interval contains the minimum radius and $C_p$ contains every element of $M_p$, simultaneously for all $p$, including a level selected from the data.

*Proof.* On the simultaneous band event, taking infima in the inequalities $a_p \leq G_p \leq b_p$ gives the first assertion. For every $v \in M_p$, the lower bound $a_p(v)$ is at most $G_p^*$, which is at most the infimum of the upper band. Thus $v$ belongs to $C_p$. The same event holds jointly over $p$.

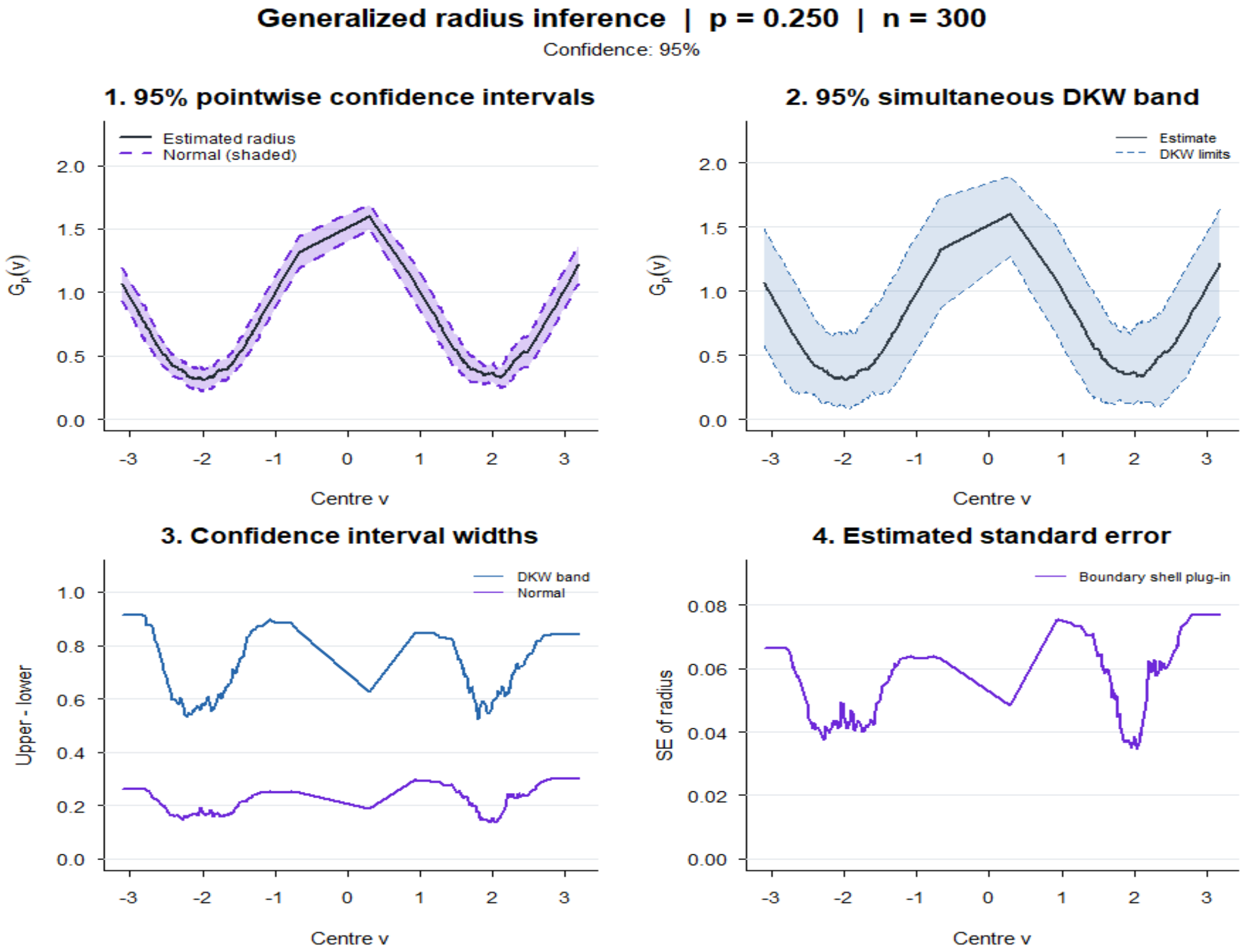

Figure 3. 95% pointwise intervals and simultaneous DKW bands for a bimodal normal example ($n = 300, p = 0.25$) with widths and estimated standard errors.

The figure illustrates radius inference at $p = 0.25$ and $n = 300$. The two radius minima reflect distinct concentration regions. The simultaneous DKW bands are wider than the normal pointwise intervals which reflecting the cost of simultaneous coverage. Smaller standard errors near the minimizing centres indicate greater estimation precision in regions of higher combined boundary density.

## 3.3 Robustness properties

For a fixed center, consider the contamination model (Hampel, 1986)

$$F_\varepsilon = (1 - \varepsilon)F + \varepsilon H,$$

where $H$ is an arbitrary distribution and $\varepsilon$ is the contamination proportion. Explosion and implosion refer to an arbitrarily large or vanishing radius, respectively.

**Theorem 5.** (Fixed centre breakdown)

The explosion and implosion thresholds and overall scale breakdown point are

$$\varepsilon^*_{\text{exp}} = 1 - p, \qquad \varepsilon^*_{\text{imp}} = p.$$

where

$$\varepsilon^*(G_p) = \min\{p, 1 - p\}.$$

*Proof.* For each $r$, the contaminated distance CDF lies between $(1 - \varepsilon)F_v(r)$ and $(1 - \varepsilon)F_v(r) + \varepsilon$. If $\varepsilon < 1 - p$, the radius is bounded above by the distance quantile of order $p/(1 - \varepsilon)$, uniformly in $H$. If $\varepsilon > 1 - p$, a point mass at arbitrarily large distance makes the radius arbitrarily large. The infimum explosion threshold is therefore $1 - p$.

If $\varepsilon < p$, the radius is bounded below by the strictly positive distance quantile of order $(p - \varepsilon)/(1 - \varepsilon)$. At $\varepsilon \geq p$, contamination at $v$ makes the radius zero. This proves the implosion threshold and overall breakdown. The median radius maximizes the smaller of the two thresholds. For infinitesimal contamination, define the influence function of $T_{p,v}(F) = G_p(v, F)$ as

$$IF(x; T_{p,v}, F) = \lim_{\varepsilon \downarrow 0} \frac{T_{p,v}(F_\varepsilon) - T_{p,v}(F)}{\varepsilon},$$

where $F_\varepsilon = (1 - \varepsilon)F + \varepsilon\delta_x$.

**Theorem 6.** (Influence function) Under Theorem 3 regularity conditions, for $x$ not on a shell boundary,

$$IF(x; G_p(v), F) = \frac{p - \mathbf{1}_{\{|x-v| \le G_p(v)\}}}{f\left(L_p(v)\right) + f\left(R_p(v)\right)}.$$

*Proof.* Under point mass contamination, differentiating the distance probability identity at $\varepsilon = 0$, with the contamination indicator locally constant, gives

$$-F_v\left(G_p(v)\right) + f_v\left(G_p(v)\right) \left.\frac{\partial G_\varepsilon}{\partial \varepsilon}\right|_{\varepsilon=0} + \mathbf{1}_{\{|x-v| \le G_p(v)\}} = 0.$$

Since $F_v\left(G_p(v)\right) = p$ and the distance density at the radius equals $S_p(v)$, solving gives the influence function. Equivalently,

$$IF(x; G_p(v), F) = \Lambda_p(v)[p - 1\{|x - v| \le G_p(v)\}].$$

At $x$ exactly on either boundary, the contaminated quantile remains at the old radius for small positive $\varepsilon$; the directional influence is zero.

The gross error sensitivity, the supremum of the absolute influence over $x$, is

$$\gamma^*(G_p(v), F) = \Lambda_p(v) \max\{p, 1 - p\}.$$

Although $\max(p, 1 - p)$ is smallest at $p = 0.5$, the gross error sensitivity also depends on $\Lambda_p(v)$. The mean of the influence function under $F$ is zero and its second moment is

$$\sigma_p^2(v) = \Lambda_p^2(v)[p(1 - p)^2 + (1 - p)p^2] = p(1 - p)\Lambda_p^2(v).$$

This is the asymptotic variance in Theorem 3, linking robustness and statistical uncertainty to boundary concentration.

These robustness results concern a prespecified centre and probability, not an estimated minimizing centre or adaptively selected probability.

## 4. Shell fields and multiscale concentration

### 4.1 Empirical shell fields

A shell neighborhood stabilizes directional estimates relative to pointwise empirical slopes. The individual boundary counts are uniform kernel local estimates (Loftsgaarden & Quesenberry, 1965; Wand & Jones, 1995) .

For a fixed centre $v$, probability level $p$ and shell bandwidth $\varepsilon > 0$, define the empirical shell set as

$$\mathrm{A}_{p,\varepsilon}(v) = \left\{i: \left||X_i - v| - \hat{G}_{p,n}(v)\right| < \varepsilon\right\}.$$

Let $N_{p,\varepsilon}$ be the shell size. The shell-sign estimate is

$$\hat{\Gamma}_{p,\varepsilon}(v) = \frac{1}{N_{p,\varepsilon}(v)} \sum_{i \in \mathcal{A}_{p,\varepsilon}(v)} \operatorname{sign}(v - X_i).$$

Define the left and right shell counts as

$$N_L(v) = \sum_{i=1}^{n} \mathbf{1}_{\{i \in \mathcal{A}_{p,\varepsilon}(v), X_i < v\}}, \qquad N_R(v) = \sum_{i=1}^{n} \mathbf{1}_{\{i \in \mathcal{A}_{p,\varepsilon}(v), X_i > v\}}.$$

If $\varepsilon$ is smaller than the estimated radius, the centre itself is not in the shell and the left and right windows are disjoint. For a positive total count,

$$\hat{\Gamma}_{p,\varepsilon}(v) = \frac{N_L(v) - N_R(v)}{N_L(v) + N_R(v)}.$$

The boundary density estimates and their sum are

$$\hat{f}_L(v) = \frac{N_L(v)}{2n\varepsilon}, \quad \hat{f}_R(v) = \frac{N_R(v)}{2n\varepsilon}, \quad \hat{S}(v) = \frac{N_L(v) + N_R(v)}{2n\varepsilon}.$$

and

$$\hat{\Lambda}_{p,\varepsilon}(v) = \frac{2n\varepsilon}{N_L(v) + N_R(v)}.$$

The expansion estimate is the reciprocal of the combined count-based density. Substitution into Proposition 4 recovers the same individual boundary estimates. The fixed-centre consistency conditions of Section 3.2 apply; an empty shell should be treated as missing, not as zero expansion. If centre observations occur in a wider shell, their signs are zero and the sign-average denominator includes them.

For an exponential law of rate $\lambda$, write $q_p = -\log(1 - p)/\lambda$ and $v^* = q_p/2$. Direct solution of the probability identity gives

$$G_p(v) = \begin{cases} q_p - v, & v \le v_p^*, \\ \dfrac{1}{\lambda} \operatorname{arsinh}\left(p e^{\lambda v}/2\right), & v > v_p^*. \end{cases}$$

Its left and right derivatives at $v_p^*$ are $-1$ and $p/(2 - p)$, respectively; hence

$$\partial_C G_p(v_p^*) = [-1, p/(2 - p)].$$

This strict global radius minimum moves right as $p$ increases, whereas the density mode remains at the lower support boundary.

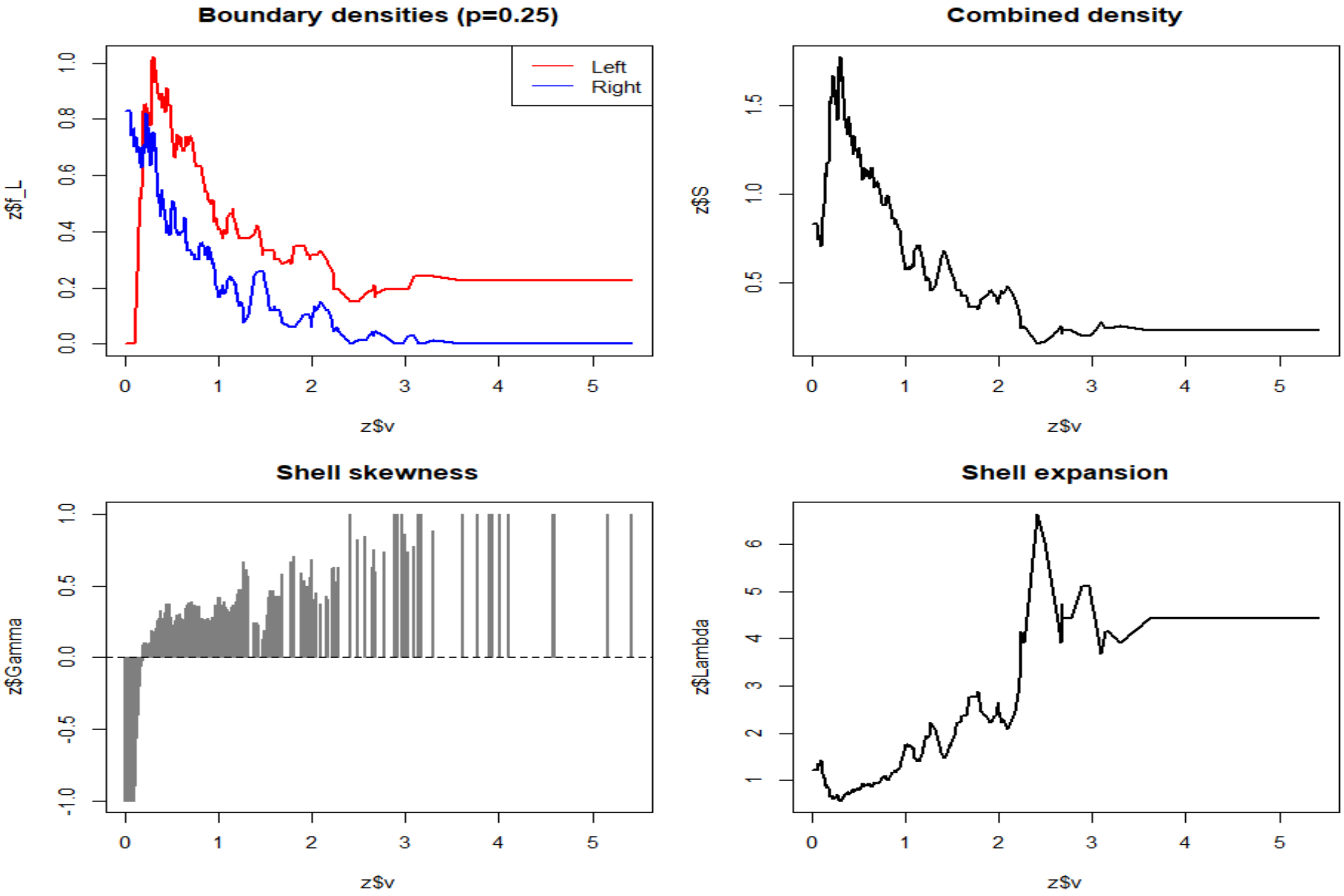

Figure 4. Estimated boundary densities, combined boundary density, shell skewness and expansion fields for an exponential sample $(n = 300, p = 0.25)$.

The relationship between boundary densities, shell skewness and probability expansion at $p = 0.25$ is illustrated in Figure 4. As the left boundary density becomes increasingly dominant, the shell skewness field approaches $+1$ while a decline in the combined boundary density is accompanied by an increase in the expansion field. These complementary patterns characterize directional asymmetry and variations in local probability concentration.

## 4.2 Density recovery and limiting modal geometry

For a radius interval with mass $p$,

$$p = \int_{v-G_p(v)}^{v+G_p(v)} f(x)\,dx,$$

The mean density inside the interval is therefore

$$W_{1,p} = \frac{p}{2G_p(v)} = \frac{1}{2G_p(v)} \int_{v-G_p(v)}^{v+G_p(v)} f(x)\,dx.$$

**Proposition 6.** (Local density recovery) If $f$ is positive and continuous at $v$, then

$$f(v) = \lim_{p \downarrow 0} W_{1,p} = \lim_{p \downarrow 0} \left( \frac{p}{2G_p(v)} \right).$$

*Proof.* The radius decreases to zero as $p$ decreases to zero. The interval average density converges to $f(v)$ by continuity. If $f$ is twice continuously differentiable near $v$, a symmetric Taylor expansion yields

$$W_{1,p}(v) = f(v) + \frac{G_p^2(v)}{6} f''(v) + o\left(G_p^2(v)\right)$$

The curvature term quantifies the leading averaging bias. Neither this interval average nor $1/2\Lambda_p(v)$, the mean boundary density, is generally equal to $f(v)$ at fixed $p$. Developing and comparing complete density estimators is beyond the present study.

**Theorem 7.** (Local convergence to density modes)

Let $m$ be an isolated interior density mode. Suppose $f$ is continuous and strictly positive on a closed neighbourhood of $m$ and that $m$ is the unique maximiser on that neighbourhood. There exists a closed interval $J$ containing $m$ in its interior such that, for sufficiently small $p$, every minimizer of $G_p$ over $J$ lies in its interior and converges to $m$ as $p$ decreases to zero. If additionally, $f$ is twice continuously differentiable with $f'' < 0$ throughout a neighbourhood of $J$, then this minimizer is unique and strict for sufficiently small $p$.

*Proof.* Choose $J$ inside the positive neighbourhood. On a slightly larger compact interval the density is bounded below by $c > 0$ and is uniformly continuous. For small $p$, every radius centred in $J$ is at most $p/2c$; its interval lies inside the larger neighbourhood. The mean density inside the radius interval therefore converges to $f$ uniformly on $J$. Taking reciprocals (the density is bounded below) gives

$$\sup_{v \in J} \left| \frac{G_p(v)}{p} - \frac{1}{2f(v)} \right| \to 0.$$

The reciprocal density has a unique minimizer at $m$ on $J$, so uniform convergence implies that all minimizing centres approach $m$ and hence are eventually interior. If $f'' < 0$, then at any stationary centre the boundary densities coincide at $c_0 > 0$ and $f'(L) > f'(R)$. The curvature identity in Proposition 4 gives a strictly positive second derivative there. Every stationary point on $J$ is consequently a strict local minimum; two such points would force an interior stationary maximum between them, a contradiction. The interior minimizing centre is thus unique and strict.

The theorem concerns isolated interior modes in the small probability limit. At a fixed $p$ a minimum instead describes concentration at that probability scale, and nonsmooth support-boundary modes require separate treatment.

## 4.3 Persistent concentration regions

At each level $p_j$ of a probability grid, define the set of strict local minima (distinct from the global minimizing set $M_p$)

$$M(p_j) = \{v : G_{p_j}(v) \text{ has a strict local minimum at } v\}.$$

and the shell concentration count

$$K_S(p_j) = N_{M(p_j)}.$$

For isolated nondegenerate stationary points, negative to positive derivative crossings locate minima while positive to negative crossings indicate separators. Persistence across probabilities may distinguish stable concentration features from sampling fluctuations, but the count need not be monotone in $p$.

An operational procedure evaluates the radius over a centre grid for a prespecified probability grid, smooths the profiles, retains local minima above a prescribed prominence, and matches neighbouring minima within a fixed spatial tolerance across adjacent probabilities. Tracks surviving a specified number of scales represent persistent regions. A deterministic choice of smoothing, prominence, matching and tie-breaking is needed for reproducibility.

# 5. Monte Carlo study

A Monte Carlo simulation study is conducted to evaluate the finite sample performance of the proposed framework under different distributional settings.

## 5.1 Design and performance measures

The study evaluates the empirical radius, shell fields, fixed-centre inference and minimum-radius diagnostics. Four populations represent symmetric, asymmetric, separated bimodal and contaminated designs: $N(0,1)$, exponential with rate $1$, $0.5N(-2,0.5^2) + 0.5N(2,0.5^2)$, and $0.95N(0,1) + 0.05N(7,0.6^2)$. For each population $n = 100$ or $300$, 5000 independent samples were generated, with the same sample used at $p = 0.10, 0.25, 0.50$.

Population radii were obtained by numerical inversion of the probability identity at 121 equally spaced centres between the 2.5th and 97.5th population percentiles (starting at zero for the exponential). Exact boundary fields followed Proposition 4. The empirical radius used the inverse empirical quantile; the shell half-width was the smaller of 0.6 times the sample IQR times $n^{-1/3}$ and 0.45 times the empirical radius. Nonregular population boundary points and undefined field estimates were excluded from field and normal-interval summaries; all evaluated shell denominators were positive in this experiment.

Accuracy is reported as the root mean squared grid error (RGE), averaging squared errors over the centres and replications; $G$ and $\Lambda$ are divided by the population IQR ($s_F = \mathrm{IQR}(F)$) to compare scales while $\Gamma$ is dimensionless

$$RGE_G = \sqrt{\frac{1}{Bm}\sum_{b=1}^{B}\sum_{j=1}^{m}\left[\frac{\hat{G}_p^{(b)}(v_j) - G_p(v_j)}{s_F}\right]^2}.$$

and

$$RGE_{\Gamma} = \sqrt{\frac{1}{B}\sum_{b=1}^{B}\mathrm{MSE}_{\Gamma,b}}.$$

The centre MAE is the mean distance from the empirical grid minimizer to the nearest population grid minimizer divided by the population IQR.

$$MAE_{centre} = \frac{1}{B}\sum_{b=1}^{B}\frac{\mathrm{dist}(\hat{v}_{p,b}^{*}, M_p)}{\mathrm{IQR}(F)}.$$

For local concentration counts, a Gaussian grid smoother with standard deviation 0.04 times the population IQR and minimum prominence 0.05 times that IQR is applied identically to the empirical and population profiles. Count recovery means exact agreement with this prominence-qualified population count, not the generating mixture count. Oracle scales and evaluation domains standardize the design; they are not proposed tuning choices for unknown distributions.

For inference, normal plug-in and exact binomial intervals were compared by mean pointwise coverage and mean width (scaled by population IQR); binomial endpoints use the 2.5% and 97.5% binomial quantiles, with one added to the upper rank. DKW performance was evaluated by the fraction of samples covering every displayed centre at the specified $p$.

## 5.2 Profile accuracy and concentration

We examine the estimation accuracy of the generalized radius function and its associated shell fields. Attention is given to the effects of sample size and probability level on minimizing centre estimation and concentration region recovery.

Table 1 shows that the mean RGE across the 12 population probability combinations decreases from 0.096 to 0.057 for G and from 0.247 to 0.169 for $\Gamma$ when $n$ increases from 100 to 300. The expansion field is much less stable in the bimodal design at $p = 0.50$ where some population boundary densities are very small. This is a substantive limitation of reciprocal boundary density estimation, rather than evidence of a uniformly accurate expansion field. The average centre MAE declines from 0.157 to 0.116. The prominence qualified count agrees with its population target in 74.6% and 93.4% of replications on average; notably, the exponential target at $p = 0.10$ is zero under the prescribed filter, despite the existence of a mathematical radius minimum near the support boundary.

Table 1. Radius, shell-field and concentration performance and $n$ = 100 / 300.

| Population | p | RGE G | RGE $\Gamma$ | RGE $\Lambda$ | Centre MAE | Count match (%) |
| --- | --- | --- | --- | --- | --- | --- |
| Normal | 0.10 | 0.061/0.037 | 0.328/0.196 | 0.741/0.486 | 0.266/0.205 | 42.8/95.6 |
| Normal | 0.25 | 0.071/0.041 | 0.195/0.130 | 0.443/0.304 | 0.212/0.165 | 88.0/99.6 |
| Normal | 0.50 | 0.075/0.045 | 0.157/0.109 | 0.396/0.302 | 0.159/0.104 | 95.6/100.0 |
| Exponential | 0.10 | 0.118/0.072 | 0.353/0.220 | 2.381/2.035 | 0.168/0.082 | 20.8/80.8 |
| Exponential | 0.25 | 0.104/0.061 | 0.210/0.142 | 1.019/0.602 | 0.096/0.043 | 90.8/100.0 |
| Exponential | 0.50 | 0.072/0.041 | 0.170/0.127 | 0.403/0.304 | 0.047/0.022 | 100.0/100.0 |
| Bimodal | 0.10 | 0.020/0.012 | 0.261/0.149 | 0.184/0.099 | 0.045/0.034 | 44.0/51.6 |
| Bimodal | 0.25 | 0.023/0.014 | 0.164/0.097 | 0.119/0.071 | 0.032/0.025 | 98.4/100.0 |
| Bimodal | 0.50 | 0.208/0.180 | 0.566/0.536 | 509/508 | 0.266/0.265 | 89.2/95.6 |
| Contaminated | 0.10 | 0.225/0.081 | 0.312/0.153 | 3.444/1.796 | 0.243/0.179 | 35.2/98.0 |
| Contaminated | 0.25 | 0.093/0.053 | 0.139/0.093 | 0.658/0.395 | 0.202/0.161 | 92.4/100.0 |
| Contaminated | 0.50 | 0.082/0.048 | 0.112/0.078 | 0.437/0.299 | 0.142/0.111 | 98.0/100.0 |

For cross-scale tracking, retained minima were greedily matched one to one by shortest distance within 0.15 population IQR between adjacent probability levels; a track had to survive all three levels. The population track counts were 1, 0, 0 and 1 for the normal, exponential, bimodal and contaminated designs. Exact track count recovery at $n = 300$ was 32.0%, 92.0%, 32.0% and 22.4%, respectively. The strict all scale rule is therefore considerably more demanding than per-level detection: resolution and matching thresholds require sensitivity analysis, especially when concentration regions merge or shift.

## 5.3 Confidence inference

This subsection evaluates the finite sample performance of the proposed confidence procedures in terms of empirical coverage and interval width. Pointwise confidence intervals and simultaneous confidence bands are compared across different distributions, sample sizes and probability levels.

Table 2. Pointwise coverage (cov) (%) and normalized mean interval widths and $n$ = 100 / 300.

| Population | $p$ | Normal cov. | Binomial cov. | Normal width | Binomial width | DKW width |
|---|---|---|---|---|---|---|
| Normal | 0.10 | 89.8/92.8 | 95.9/96.5 | 0.21/0.13 | 0.22/0.14 | 0.65/0.47 |
| Normal | 0.25 | 92.7/93.6 | 96.7/95.8 | 0.27/0.16 | 0.29/0.16 | 0.89/0.52 |
| Normal | 0.50 | 93.2/93.9 | 96.3/96.2 | 0.31/0.18 | 0.33/0.19 | 0.92/0.51 |
| Exponential | 0.10 | 88.8/91.4 | 95.9/96.5 | 0.39/0.23 | 0.40/0.25 | 1.07/0.85 |
| Exponential | 0.25 | 92.2/92.9 | 96.7/95.5 | 0.37/0.21 | 0.39/0.22 | 1.30/0.73 |
| Exponential | 0.50 | 94.5/95.8 | 98.0/97.3 | 0.29/0.17 | 0.32/0.17 | 0.90/0.48 |
| Bimodal | 0.10 | 92.0/94.0 | 95.4/96.5 | 0.08/0.04 | 0.08/0.05 | 0.29/0.22 |
| Bimodal | 0.25 | 95.0/95.2 | 95.9/95.1 | 0.10/0.05 | 0.10/0.05 | 0.61/0.19 |
| Bimodal | 0.50 | 53.2/57.7 | 96.8/94.3 | 0.30/0.29 | 0.45/0.37 | 0.67/0.54 |
| Contaminated | 0.10 | 90.6/91.7 | 95.6/96.7 | 0.50/0.26 | 0.66/0.33 | 1.90/1.68 |
| Contaminated | 0.25 | 91.8/93.1 | 96.7/95.1 | 0.35/0.20 | 0.37/0.20 | 2.16/0.71 |
| Contaminated | 0.50 | 93.8/94.3 | 96.8/96.4 | 0.34/0.19 | 0.36/0.20 | 1.04/0.56 |

Across all designs, normal pointwise coverage averages 89.0% and 90.5%, compared with 96.4% and 96.0% for the exact binomial intervals. The smallest normal coverage is observed for the bimodal population at $p = 0.50$ (53.2% and 57.7%), consistent with unstable expansion estimates in the low-density gap. DKW bands cover every evaluated centre in all 5000 replications of each cell; this conservative finite-grid outcome is not an estimate of coverage over every real centre and probability. Their mean normalized widths across designs, 1.035 and 0.622, exceed normal widths (0.291 and 0.177) and exact pointwise widths (0.331 and 0.194). These findings support the distribution-free intervals when reliable coverage is important and illustrate the trade-off between precision and simultaneous validity.

## 5.4 Sensitivity and inference on concentration centres

This subsection investigates the sensitivity of persistent concentration-region identification to probability-level selection and spatial matching criteria. It also evaluates the reliability and precision of confidence sets for minimizing centres and confidence intervals for the minimum radius.

Table 3. Sensitivity of persistent-track recovery. Targets are population track counts; percentages report agreement for $n = 100/300$.

| Population | Target A | Match A (%) | Target B | Match B (%) | Target C | Match C (%) |
|---|---|---|---|---|---|---|
| Normal | 1 | 21.2/32.0 | 1 | 77.2/73.2 | 1 | 80.8/84.4 |
| Exponential | 0 | 80.4/92.0 | 0 | 66.8/86.8 | 0 | 67.6/86.8 |
| Bimodal | 0 | 40.4/32.0 | 2 | 44.0/51.6 | 0 | 40.4/32.0 |
| Contaminated | 1 | 16.8/22.4 | 1 | 65.2/61.6 | 1 | 72.0/86.0 |

Rule A requires survival across all three levels with tolerance 0.15 IQR; rule B uses just $p$=0.10 and 0.25 with the same tolerance; rule C retains all three levels but increases tolerance to 0.30 IQR. Table 3 shows that widening the matching tolerance raises normal and contaminated recovery at $n$=300 to 84.4% and 86.0%, respectively. The bimodal population has two target tracks under rule B but none under rules A or C because the two low-probability regions merge into a single central prominence qualified minimum at half probability, outside both matching tolerances. Recovery of a zero target must not be interpreted as successful recovery of the generating modes. Persistence results depend on the selected scale range as well as the matching rule.

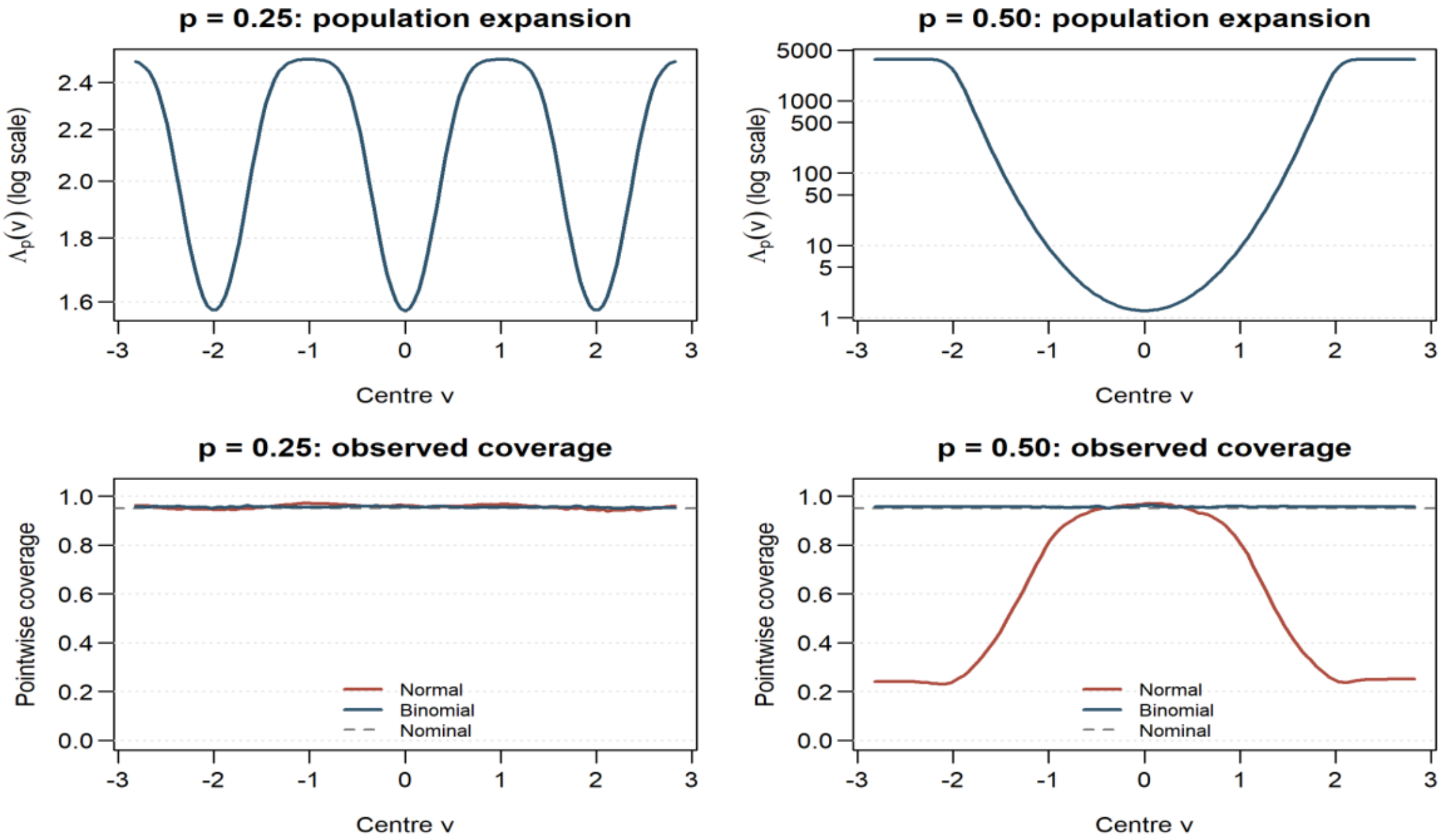

Figure 5. Population expansion and observed pointwise coverage in the bimodal design at $n = 300$; 5000 replications.

Figure 5 shows why the normal approximation is unreliable at $p = 0.5$ in this separated mixture. As the shell boundaries approach the low-density gap, $\Lambda$ can become extremely large. The empirical expansion estimate need not resolve such low densities, and the normal approximation is not uniformly accurate across the displayed centres. The binomial interval avoids estimating the boundary densities and exhibits markedly more stable coverage.

Table 4. DKW-based grid minimizing center sets and minimum radius interval widths, $n = 100/300$.

| Population | p | Grid retained (%) | Minimizer coverage (%) | Min. radius width |
| --- | --- | --- | --- | --- |
| Normal | 0.25 | 100.0/89.5 | 100.0/100.0 | 0.49/0.32 |
| Normal | 0.50 | 93.4/65.8 | 100.0/100.0 | 0.68/0.38 |
| Exponential | 0.25 | 100.0/48.0 | 100.0/100.0 | 0.34/0.20 |
| Exponential | 0.50 | 55.1/33.0 | 100.0/100.0 | 0.58/0.30 |
| Bimodal | 0.25 | 100.0/66.1 | 100.0/100.0 | 0.33/0.13 |
| Bimodal | 0.50 | 100.0/100.0 | 100.0/100.0 | 0.53/0.43 |
| Contaminated | 0.25 | 100.0/39.7 | 100.0/100.0 | 0.50/0.31 |
| Contaminated | 0.50 | 43.3/29.6 | 100.0/100.0 | 0.72/0.39 |

As reported in Table 4, every population-grid minimizer was contained within the corresponding confidence set across all replications. At $n = 100$ and $p = 0.25$, the lower DKW bound is zero, resulting in the retention of all grid points. At $n = 300$, the retained proportion decreases considerably for three populations. For the bimodal distribution at $p = 0.50$, the confidence set encompasses the entire grid at both sample sizes, reflecting limited centre localization and the conservativeness of the simultaneous bounds. These findings demonstrate that guaranteed coverage does not necessarily ensure precise localization. Nevertheless, the confidence interval for the minimum radius narrows with increasing sample size, even when uncertainty regarding the minimizing centre remains substantial.

## 6. Real data application

The proposed framework is illustrated using the Old Faithful dataset, comprising 272 eruption durations. To obtain a smooth representation of the empirical shell skewness field while preserving its theoretical bounds, a quasi-binomial generalized additive model (GAM) with a logit link is employed (Wedderburn, 1974; Wood, 2017). Specifically,

$$\text{logit}\{\pi_p(v)\} = \beta_0 + s(v), \qquad \tilde{\Gamma}_p(v) = 2\hat{\pi}_p(v) - 1,$$

Where $\hat{\pi}_p(v) = \frac{N_L(v)}{N_L(v)+N_R(v)}$ denotes the left-shell proportion. This formulation accommodates unequal shell counts and ensures that the smoothed field remains within $[-1,1]$. A reconstructed radius profile is subsequently obtained by integrating the smoothed shell field and calibrating its grid minimum to the empirical radius minimum.

As illustrated in Figure 6, two persistent concentration regions are identified across a broad range of probability levels, with $p = 0.25$ selected according to the persistence criterion. The empirical radius exhibits two minima near 2.0 and 4.5 minutes, separated by a local maximum near 3.0 minutes. Complementary information on boundary concentration and directional imbalance is provided by the expansion field and directional shell counts. Variations in the expansion field reflect changes in the combined boundary density. The identified concentration regions are consistent with the underlying bimodal structure but do not constitute formal classifications of individual eruptions.

Through quasi-binomial smoothing, a bounded shell field with three principal zero crossings is obtained, corresponding to the two minima and the intervening maximum. The reconstructed radius closely follows the empirical profile while differentiation of the smoothed shell field reveals its local curvature. These findings demonstrate the effectiveness of bounded smoothing in reducing empirical fluctuations while preserving prominent concentration features.

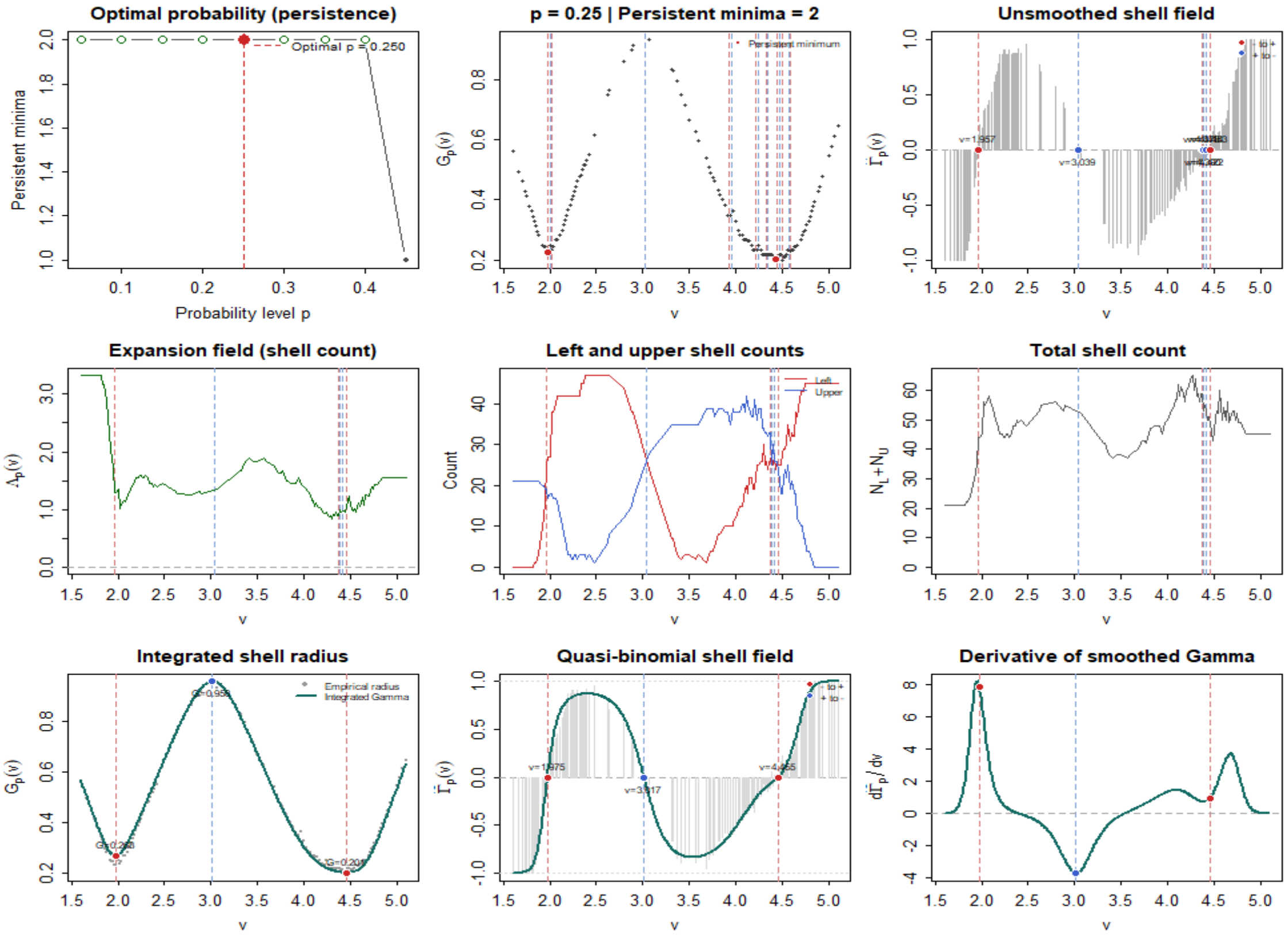

Figure 6. Old Faithful shell diagnostics (n = 272, p = 0.25) based on probability selection, radius, shell skewness, expansion and quasi binomial first and second derivatives.

# 7. Conclusion

The generalized radius surface integrates probability concentration, directional boundary imbalance and probability expansion within a unified distributional framework. Its mathematical properties establish the foundations for stability and distributional characterization while classical and Clarke derivatives provide complementary descriptions of smooth and non-smooth distributional geometry. The statistical foundations of the proposed framework are established through the consistency of empirical radius profiles and their minimizing centres, quantile asymptotic, confidence bands, and fixed-centre robustness properties.

The joint quantile limit and simultaneous confidence sets extend inference to comparisons and minimizer localization, respectively. The limiting behaviour of the radius function at small probability levels provides a theoretical basis for understanding the relationship between local radius minima and isolated density modes. The Monte Carlo results indicate that profile estimation and concentration count recovery improve with increasing sample size. However, expansion estimates and normal confidence intervals become unreliable in regions of low boundary density. Exact pointwise intervals generally achieve coverage close to the nominal level while simultaneous DKW bands tend to be more conservative. The identification of persistent concentration regions remains sensitive to the choice of probability levels and cross scale matching thresholds. The Old Faithful application demonstrates how the shell fields provide complementary insights into distributional structure. Further research could explore shape constrained slope estimation, more stable estimation of reciprocal boundary densities, and data-driven procedures for selecting probability levels and shell bandwidths.

# References

Aghamohammadi, S. Z. (2026). Nonparametric Confidence Intervals and Pitman Closeness of Joint Records to Population Quantiles. *Journal of the Indian Society for Probability and Statistics*, *27*(2), 1241–1264. https://doi.org/10.1007/s41096-026-00301-y

Ameijeiras-Alonso, J., Crujeiras, R. M., & Rodriguez-Casal, A. (2021). **multimode**: An *R* Package for Mode Assessment. *Journal of Statistical Software*, *97*(9). https://doi.org/10.18637/jss.v097.i09

Bahadur, R. R. (1966). A Note on Quantiles in Large Samples. *The Annals of Mathematical Statistics*, *37*(3), 577–580. https://doi.org/10.1214/aoms/1177699450

Chasani, P., & Likas, A. (2025). Statistical modeling of univariate multimodal data. *Neurocomputing*, *648*, 130719. https://doi.org/10.1016/j.neucom.2025.130719

Chaudhuri, P., & Marron, J. S. (1999). SiZer for Exploration of Structures in Curves. *Journal of the American Statistical Association*, *94*(447), 807–823. https://doi.org/10.1080/01621459.1999.10474186

Chazal, F., Cohen-Steiner, D., & Mérigot, Q. (2011). Geometric Inference for Probability Measures. *Foundations of Computational Mathematics*, *11*(6), 733–751. https://doi.org/10.1007/s10208-011-9098-0

Clarke, F. H. (1990). *Optimization and Nonsmooth Analysis*. Society for Industrial and Applied Mathematics. https://doi.org/10.1137/1.9781611971309

Elamir, E. H. (2026). *Median Radial Function: A Robust, Covariance-Free Framework and Applications* (Version 1). arXiv. https://doi.org/10.48550/ARXIV.2605.13439

Elamir, E. H., & Seheult, A. H. (2003). Trimmed L-moments. *Computational Statistics & Data Analysis*, *43*(3), 299–314. https://doi.org/10.1016/S0167-9473(02)00250-5

Grubel, R. (1988). The Length of the Shorth. *The Annals of Statistics*, *16*(2), 619–628. https://doi.org/10.1214/aos/1176350823

Hampel, F. R. (Ed.). (1986). *Robust statistics: The approach based on influence functions*. Wiley.

Hyndman, R. J., & Fan, Y. (1996). Sample Quantiles in Statistical Packages. *The American Statistician*, *50*(4), 361–365. https://doi.org/10.1080/00031305.1996.10473566

Loftsgaarden, D. O., & Quesenberry, C. P. (1965). A Nonparametric Estimate of a Multivariate Density Function. *The Annals of Mathematical Statistics*, *36*(3), 1049–1051. https://doi.org/10.1214/aoms/1177700079

Massart, P. (1990). The Tight Constant in the Dvoretzky-Kiefer-Wolfowitz Inequality. *The Annals of Probability*, *18*(3), 1269–1283. https://doi.org/10.1214/aop/1176990746

Olsen, K., Hoeegh, R. M., & Morup, M. (2024). Think global, adapt local: Learning locally adaptive K-nearest neighbor kernel density estimators. *Proceedings of Machine Learning Research*, 4114–4122.

Polonik, W. (1997). Minimum volume sets and generalized quantile processes. *Stochastic Processes and Their Applications*, *69*(1), 1–24. https://doi.org/10.1016/S0304-4149(97)00028-8

Proksch, K., Weitkamp, C. A., Staudt, T., Lelandais, B., & Zimmer, C. (2022). *From Small Scales to Large Scales: Distance-to-Measure Density based Geometric Analysis of Complex Data* (Version 3). arXiv. https://doi.org/10.48550/ARXIV.2205.07689

Provost, S. B., Yang, Z., & Ahmed, S. E. (2022). Securing Density Estimates via Smooth Moment-Based Empirical Distribution Function Approximants. *Journal of the Indian Society for Probability and Statistics*, *23*(1), 1–18. https://doi.org/10.1007/s41096-022-00119-4

R Core, T. (2026). R: A language and environment for statistical computing. *Foundation for Statistical Computing. r-Project.Org*.

Racine, J. S., Li, Q., & Wang, Q. (2024). Boundary-adaptive kernel density estimation: The case of (near) uniform density. *Journal of Nonparametric Statistics*, *36*(1), 146–164. https://doi.org/10.1080/10485252.2023.2250011

Ronchetti, E. (2021). The main contributions of robust statistics to statistical science and a new challenge. *METRON*, *79*(2), 127–135. https://doi.org/10.1007/s40300-020-00185-3

Silverman, B. W. (1981). Using Kernel Density Estimates to Investigate Multimodality. *Journal of the Royal Statistical Society Series B: Statistical Methodology*, *43*(1), 97–99. https://doi.org/10.1111/j.2517-6161.1981.tb01155.x

Van Der Vaart, A. W., & Wellner, J. A. (1996). *Weak Convergence and Empirical Processes*. Springer New York. https://doi.org/10.1007/978-1-4757-2545-2

Wand, M. P., & Jones, M. C. (1995). *Kernel Smoothing*. Springer US. https://doi.org/10.1007/978-1-4899-4493-1

Wedderburn, R. W. M. (1974). Quasi-likelihood functions, generalized linear models, and the Gauss—Newton method. *Biometrika*, *61*(3), 439–447. https://doi.org/10.1093/biomet/61.3.439

Wood, S. N. (2017). *Generalized Additive Models: An Introduction with R* (2nd ed.). Chapman and Hall/CRC. https://doi.org/10.1201/9781315370279